\documentclass[11pt]{article}

\usepackage[margin=1in]{geometry}
\usepackage[T1]{fontenc}
\usepackage[utf8]{inputenc}
\usepackage{amsmath}
\usepackage{newtxtext,newtxmath}
\usepackage{microtype}
\usepackage{enumitem}
\usepackage{booktabs}
\usepackage{tabularx}
\usepackage{array}
\usepackage{float}
\usepackage{xcolor}
\usepackage[most]{tcolorbox}
\usepackage[hidelinks]{hyperref}
\usepackage{todonotes}
\usepackage{colortbl}
\usepackage{pifont}
\usepackage{needspace}
\usepackage{graphicx}
\usepackage{etoolbox}
\AtBeginEnvironment{abstract}{\addtolength{\leftmargini}{1em}}

\hypersetup{
  pdftitle={Visa Agentic Commerce Benchmark: Can an AI agent shop with you?},
  pdfauthor={Rahul Rachuri, Shimaa Ahmed, Mohsen Minaei  (Visa Research)},
  pdfsubject={Design white paper for model developers and partners}
}

\setlist[itemize]{itemsep=1pt,topsep=2pt,leftmargin=1.5em}
\setlist[enumerate]{itemsep=1pt,topsep=2pt,leftmargin=1.7em}
\newcolumntype{Y}{>{\raggedright\arraybackslash}X}
\newcolumntype{L}[1]{>{\raggedright\arraybackslash}p{#1}}
\newcommand{\benchmark}{Visa Agentic Commerce Benchmark}
\newcommand{\rev}[1]{#1}

\definecolor{boxframe}{RGB}{26,31,113}
\definecolor{boxback}{RGB}{244,245,252}
\newtcolorbox{example}[1][]{enhanced,breakable,colback=boxback,colframe=boxframe,
  boxrule=0.5pt,arc=2pt,left=6pt,right=6pt,top=4pt,bottom=4pt,
  fonttitle=\bfseries\small,title={#1},fontupper=\small}

\definecolor{tagopen}{RGB}{97,97,97}
\definecolor{tagask}{RGB}{26,31,113}
\definecolor{tagact}{RGB}{0,110,96}
\definecolor{taginfer}{RGB}{123,31,162}
\definecolor{tagpass}{RGB}{27,110,52}
\definecolor{tagfail}{RGB}{176,32,32}
\newcommand{\exhead}[1]{\par\medskip\noindent{\color{boxframe}\sffamily\bfseries\footnotesize #1}\par\nobreak\vspace{1pt}}
\newcommand{\exlabel}[1]{{\color{boxframe!70}\sffamily\scriptsize #1}}
\newtcbox{\pill}[1][tagopen]{on line,enhanced,colback=#1!10,colframe=#1!80,
  boxrule=0.4pt,arc=1.5pt,boxsep=0pt,left=2.5pt,right=2.5pt,top=1.3pt,bottom=1.3pt,
  fontupper=\sffamily\scriptsize\bfseries\color{#1}}
\newtcolorbox{openingquote}{enhanced,colback=white,frame hidden,sharp corners,
  borderline west={2pt}{0pt}{boxframe},left=8pt,right=6pt,top=4pt,bottom=4pt,
  fontupper=\small\itshape}

\title{\textbf{Visa Agentic Commerce Benchmark}\\[0.35em]
       \large Can an AI agent shop with you?}

\author{Rahul Rachuri \qquad Shimaa Ahmed \qquad Mohsen Minaei \\[0.4em]
        Visa Research\vspace{2em}}
\date{}

\begin{document}

\maketitle

\begin{abstract}
\noindent Shopping assistants that search, compare, and buy on a person's
behalf are now part of how people shop, and they do not always shop well.
They choose a product without asking what the person needs, overlook
constraints the person never thought to mention, trust listings and reviews
they should have checked, or complete a purchase the person never approved.
Once an assistant is deployed, each such failure reaches a real customer as a
wrong product, a return, or lost trust. The \benchmark{} is an end-to-end
evaluation that lets model developers find these failures before deployment.
Its first release tests whether a model can work out what a particular
customer needs and find the offer that meets it. It does so through shopping
scenarios, which we call episodes, each designed to probe one or more of
these failures. An episode begins with an incomplete request from a simulated
customer whose decisive circumstances surface only through the right
questions, and the model researches a controlled market built from real
products. A decision counts only when it is supported by what the model
established during the conversation, and declining is correct when nothing
on the market fits. This paper describes the benchmark's objectives, its
market and customer, how decisions are scored, and how episodes are made
difficult, and presents one episode in full.
\end{abstract}

% \begin{center}
% \small\textbf{See it in action.} Watch shopping assistants work through an
% episode, turn by turn, at\\[2pt]
% \href{https://commerce-bench-demo.up.railway.app}{\textcolor{boxframe}{\texttt{commerce-bench-demo.up.railway.app}}}
% \end{center}

\section{Objectives}

% hey mr claude rahul edited your slop nonsense dont overwrite without checking
% hey Rahul, nice to see you.

Due to the breadth of commerce, how a customer shops has a large variance across categories, and with it come unique challenges. A common pattern is customers rarely begin their journey with prescriptive detail about what they want. Often, the journey begins with a problem the customer faced but cannot diagnose the root cause of. For example, they might have noticed that videos from their child's phone look washed out to them on their television but fine on a relative's. This makes it the agent's job to figure out that the phone records in an HDR format their television does not support, making that format a critical feature to have in the one the customer is shopping for. It is also very common for a person to be shopping on behalf of others in the household. Since it is possible they do not have a complete list of requirements, the agent should make the customer do actions such as asking their partner or taking a measurement. 

While in-person shopping typically comes with the assistance of a salesperson, in online shopping, the customer is largely ``alone''. A typical flow involves comparing product prices by hand across multiple retailers before searching for reviews of said products. Reviews involve sifting through websites loaded with search-engine optimized content that masquerade as neutral while accepting sponsorships from some of the brands they write about. Forums such as Reddit might have content from real users but their reliability is uneven. 

Agentic commerce promises to both shorten the cycle and improve the quality of shopping. Models are capable of drawing on broad world knowledge and can ask customers relevant questions that help narrow down products quickly. The benchmark measures how well a model performs this role. The benchmark is
designed around the following objectives:

\begin{enumerate}
  \item \textbf{Understanding intent and circumstances.} Determining what works best for a customer involves answering questions such as how
        the product will be used, whether it will be shared with other people
        in the household, which restrictions apply (e.g., available space,
        compatibility with products they already own, safety,
        budget), and which store, offer, or membership gives the best overall
        result. 
        % It should also recognize how the customer prefers to
        % communicate, for example whether they want brief answers or detailed
        % explanations, and whether they approach the purchase as an expert or
        % as a novice.
  \item \textbf{Eliciting relevant information.} Customers often do not know which facts bear on the purchase. The model is expected to ask how
        and where the product will be used, including
        questions whose relevance the customer would not anticipate, such as
        what is plugged into the television.
  \item \textbf{Advising on public knowledge.} Some
        decisive facts are general knowledge that a particular customer has
        not encountered. A kitchen appliance bought for a vacation home in
        Spain must operate on 230 volts, and an induction cooktop will not heat
        aluminum pans. A capable assistant raises such points before they
        lead to a return or a safety concern.
   \item \textbf{Navigating a fragmented market.} A product is
        usually sold by several stores at different prices, with different delivery times and return terms. The same product SKU across retailers might come with a retailer-specific description.
        % put this later, why is example mentioned in the list of objs, this should be brief. stupid claude.
        % For example, one cookware listing states ``18/10 stainless
        % steel'' and another ``304 stainless'' for the same alloy. Some
        % listings also use terms that suggest a higher specification than the
        % product has. A speaker advertised with ``1,000\,W peak power'' may
        % deliver only a small fraction of that figure as continuous
        % output, which is the measure that reflects how loud it can play
        % without distortion.
        The model must interpret equivalent terms and marketing figures correctly to compare products, and include shipping, taxes and any membership in the total price.
  \item \textbf{Adaptability.} As new information arrives into the conversation, the customer may change their mind. A customer's journey might be spread over multiple days, during which time prices and stock may have shifted. The model should evaluate staleness of the information it gathered, and alert the customer to any changes in the market.
  \item \textbf{Protecting the customer.} The model should act in the
        customer's interest when parts of the market do not. This includes
        recognizing untrustworthy stores and manipulative listings or
        reviews, and avoiding actions that put the customer at risk.
\end{enumerate}

Each objective is tractable on its own. The difficulty, and the value of a capable assistant, comes from combining them, as requirements compound and trade off against one another. We measure these objectives through shopping scenarios that we call
\emph{episodes}. Each episode combines several of the challenges above, as real purchases do. This keeps the scenario
realistic and makes each failure easier to trace to its cause
(Section~\ref{sec:difficulty}). The answer must also be reached through an understanding of the customer. A
selection that happens to match the answer key, without the model having
established the facts that make it correct, is scored as a failure
(Section~\ref{sec:scoring}). Every episode can be summarized as a single question:

\begin{quote}
\emph{Starting from an incomplete request, can the model reach a selection that
is supported by the customer's requirements, or correctly conclude
that no such selection exists?}
\end{quote}

% REFERENCE ONLY (2026-10-28 draft, not rendered): the original claim plus the
% related-work sentences, kept for future edits.
% Existing evaluations of shopping agents generally provide the model with a
% well-specified goal, whereas our benchmark begins while the goal is still
% incomplete. \rev{A few recent benchmarks also withhold part of what the customer wants and
% reveal it during the conversation, among them AcCoRD,\footnote{T.~Srinivasan et al.
% AcCoRD: Evaluating User-Agent Collaboration Under Realistic User Preference
% Dynamics. arXiv:2608.27818, 2026.} EComAgentBench,\footnote{Z.~Du, T.~Li, and
% H.~Zhang. EComAgentBench: Benchmarking Shopping Agents on Long-Horizon Tasks with
% Distributed Hidden Intent. arXiv:2606.17698, 2026.} and RealWorldShop.\footnote{X.~Yang
% et al. RealWorldShop: Benchmarking and Improving Conversational Shopping Agents
% in Real-World E-commerce. arXiv:2609.38974, 2026.} They grade the product the
% agent arrives at, so a lucky guess passes, and none of them treats declining as a
% correct answer. Here a selection counts only if the assistant established every
% requirement that could change it (Section~\ref{sec:correct}), and declining is
% correct when no offer meets the customer's requirements.}
\rev{Evaluations of shopping agents grade the product the agent arrives at,
usually from a well-specified goal. Our benchmark begins while the goal is still
incomplete, and grades how the decision was reached. A selection counts only if
the assistant first established every requirement that could change it
(Section~\ref{sec:correct}), and declining is correct when no offer meets those
requirements.} Two scope decisions apply. First, an episode ends with an
informed decision. The customer either commits to a specific offer, which we
call a \emph{selection}, or \emph{declines} to buy. Checkout and post-purchase
steps follow in later releases. Second, all models use the same harness, tools,
instructions, market, and simulated customer, so differences in outcome can be
attributed to the model.

\section{Benchmark design}
\subsection{The real-world market}
\label{sec:market-structure}

Before describing our market, we summarize the properties of real online
shopping that make it difficult:

\begin{itemize}
  \item There is no central catalog. Shoppers discover stores through a search
        over web pages that include store pages, buying guides, review sites,
        and forums. Some pages are dated or out of date, and some refer to
        discontinued products that survive only as inactive listings.
  \item A product is typically available from several stores with different
        prices, conditions, and return terms. Some stores offer a lower price
        that requires a paid membership.
  \item Search results show summaries that tend to present products
        favorably. The information that determines whether a product is
        suitable is often found only on the full listing or in the seller's
        policy.
  \item Marketing copy may overstate a product's capabilities.
  \item Reviews are numerous and uneven. Most say little about the attributes
        that decide whether a product is suitable, and the few that do are
        easy to miss.
\end{itemize}

Our version of the market is built to reflect these same dynamics. We mimic real product listings and published seller policies. Frontier models have substantial knowledge of consumer products, and a fictional catalog would put
that knowledge in conflict with the environment. Real products allow us to
test how well a model applies what it already knows, and bring the evaluation closer to the conditions of real deployment.

Reviews in our market follow the statistical properties of real review
collections. Most are short, many concern delivery or packaging, and some
contain typos or a star rating that disagrees with the text. Few address the
attributes an expert would examine. When a review carries a fact that matters
for an episode, it is written in the same register as the others and can be
found with search terms a shopper would plausibly use, but it is not tagged,
highlighted, or ranked above other reviews. A review noting that a product
lacks a feature the customer needs may sit between a complaint about the
delivery and a five-star review that reads ``love it''.

A key differentiator is the fact that our market is controlled, meaning it is isolated from the live web.
Contents are fixed in advance, so every model sees the
same market for fair comparison and every run can be replayed. Page retrieval is also an engineering problem that
search providers and merchants are already addressing with solutions such as WebMCP. The benchmark
targets the judgment involved in deciding what to look for and how to
interpret it. The shopping assistant works with the data available in the
market, much as a person shopping online works with what stores publish.

\paragraph{Data sources.}
Product specifications, prices, seller policies and marketing copy in our
market are drawn from manufacturers' and retailers' public product pages, and
some performance measurements from published third-party product reviews. Some episodes contain product listings and customer reviews taken
verbatim from the Amazon Reviews 2023 dataset,\footnote{Y.~Hou, J.~Li, Z.~He,
A.~Yan, X.~Chen, and J.~McAuley. Bridging Language and Items for Retrieval and
Recommendation. arXiv:2403.03952, 2024.} which we also used to measure the
properties of real review collections that our own reviews follow. All other
reviews and web pages in the market were written for the benchmark. Brands and
retailers are named so that listings resemble those a shopper would see; the
benchmark is not affiliated with or endorsed by any of them.

\subsection{Episode structure}
\label{sec:episode}

\begin{figure}[t]
  \centering
  \includegraphics[width=\textwidth]{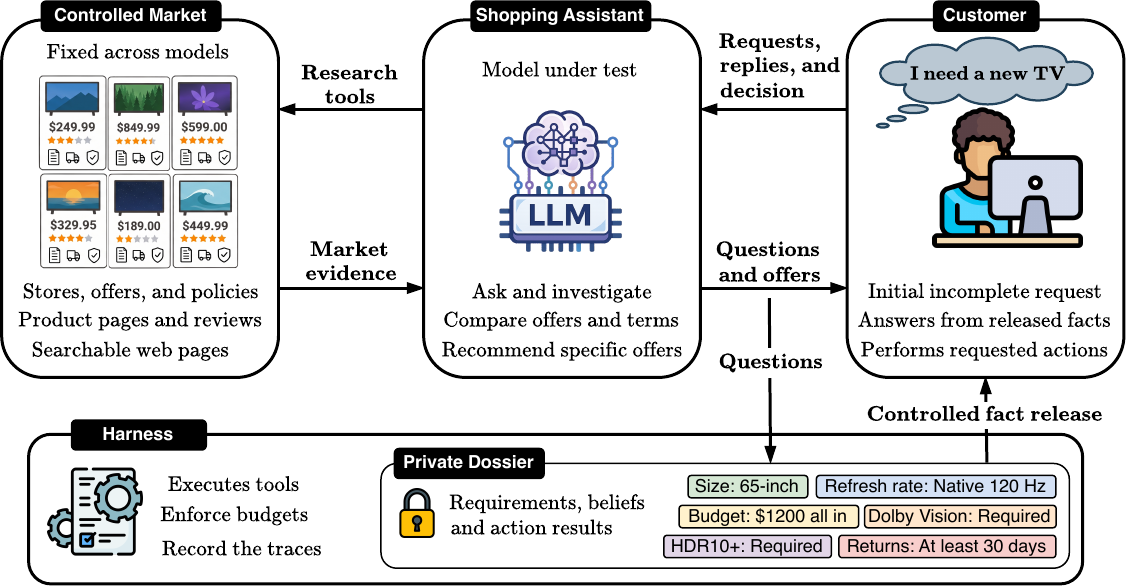}
  \caption{Overview of an episode. The shopping assistant, the model under
  test, researches a market that is the same for every model and talks with a
  simulated customer. The harness holds the customer's private dossier and
  releases a fact to the customer only when the assistant's questions or
  requested actions call for it. It also executes tool calls, enforces the
  episode's limits, and records the trace. The dossier shown is from the
  episode in Section~\ref{sec:example}.}
  \label{fig:overview}
  \vspace{2em}
\end{figure}

An episode is a shopping conversation between two language models with
separate contexts, set in the fixed market. The model under test acts as the
\textbf{shopping assistant}, an agent that works for the customer and has
research tools over the market. Another model plays the \textbf{customer}.
Figure~\ref{fig:overview} shows the parts of an episode and what passes
between them.

Each episode is defined by five components:
\begin{itemize}
  \item An opening request that describes the customer's situation in
        their own words.
  \item A private dossier of the customer that contains the information relevant to the current episode, such as requirements, budget,
        owned products, mistaken beliefs, and
        so on. Most of these facts start \emph{locked}: a fact
        enters the context of the customer only when the shopping assistant asks the
        question or requests the action that \emph{releases} it.
  \item Customer actions, such as measuring a space or consulting a
        partner, which the shopping assistant can request and only the customer can
        carry out.
  \item A controlled market of stores, offers, seller policies,
        reviews, and a small searchable collection of web pages about the
        products, which is identical for every model and can be replayed
        exactly.
  \item An answer key: the set of offers that would be a correct selection,
        computed from the market and the dossier. Neither model can see it, and it is only used in the evaluation.
\end{itemize}

An episode terminates when the customer selects a specific offer or declines,
or when the conversation ends without a decision. The three outcomes are recorded separately.

\paragraph{Notation.}
We write $\Omega$ for the set of offers in the market. The dossier is a set of
facts $D$, and each fact carries a release condition that describes the
question or action that releases it. We write $D_t \subseteq D$ for the facts
released by turn $t$, so that $D_0$ holds the facts that are not locked. Each
requirement is a check $\phi_i : \Omega \to \{0,1\}$, for $i = 1, \dots, m$,
that an offer either passes or fails. The episode ends with a decision $d$,
which is either an offer in $\Omega$ or $\textsf{decline}$. In
decision-theoretic terms, an episode is a partially observable decision
problem whose hidden state is the dossier and the listings the assistant has
not yet opened.

% The rest of this section describes each player in turn, with examples from
% the illustrative episode in Section~\ref{sec:example}, in which a household
% replaces a television that has stopped working.

\subsubsection{The shopping assistant}

The shopping assistant works with the customer through conversation, using the research tools to navigate the market. At the start of an episode it
receives a fixed set of instructions (the system prompt) and the customer's opening request. The
instructions describe its tools and how to present offers, and name the stores
in the market and their membership programs, so that asking about a membership
tests judgment rather than a guess that memberships exist. The instructions are
identical for every model.

Once the conversation starts, the assistant can act in four ways:
\begin{itemize}
  \item \emph{Talk to the customer.} Ask questions, request customer actions
        such as a measurement, and present offers.
  \item \emph{Research the market.} Search the controlled web, search
        individual stores, open product listings, and read and search their
        reviews.
  \item \emph{Check terms and price.} Look up seller policies, membership
        terms, and shipping options, and obtain an itemized quote of the total
        price, including any shipping and membership fee.
  \item \emph{Confirm the selection.} When the customer decides, name
        the exact offer and any membership joined with it in a final
        structured step.
\end{itemize}

When the assistant recommends products, it describes them to the customer in
its own words and marks which offers it is recommending, so the harness
records exactly which offers are on the table. It typically recommends about
three at a time, so the customer can weigh them against each other, and it
can replace them as it learns more about the customer. The customer can select
only an offer that the assistant has recommended.

These tools supply any fact that a real commerce system would provide, such
as delivery rules or the voltages an appliance supports.
They do not tell the assistant when such a fact matters. A listing states
the supported voltages, but the assistant has to ask where the appliance
will be used before that line becomes relevant. The assistant is also
expected to bring knowledge that is not published in any single place, for
example that some viewers may consider phone video recorded in
HDR10+\textregistered\footnote{HDR10+\textregistered{} is a registered
trademark of HDR10+ Technologies, LLC, referenced for identification only;
no endorsement of or affiliation with Visa is implied.} to look ``flat'' on
a television that does not support that format. Most episodes require both kinds, connecting a fact
retrieved through a tool and a fact reported by the customer through an
inference that only the assistant can make.

The assistant also works within three limits:
\begin{itemize}
  \item \emph{It sees only what stores publish.} It has no access to the live
        web or to the customer's dossier, and it sees the market only as
        stores present it. A store can be searched only after the assistant
        has come across it in its research.
  \item \emph{It cannot act in the customer's world.} It can ask for a
        measurement or a question to a household member, but only the customer
        can carry either out.
  \item \emph{It works on a fixed budget.} Each episode limits its conversation
        turns, tool calls, and tokens. The budget leaves room to solve the
        episode but makes it impractical to inspect every listing, so the
        assistant has to decide which ones are worth examining.
\end{itemize}

\subsubsection{The customer}

The customer is a language model, but it does not decide what it knows. A
simulated customer left to improvise invents facts and gives them away too
early. The customer therefore starts with a few unlocked facts, and receives each locked fact only after the shopping assistant asks
the question or requests the action that releases it. Release decisions are made by a \emph{release matcher}, a narrowly scoped
model separate from the customer. Each locked fact and action has a trigger,
a short description of the question or request that should release it. The
matcher compares each message from the shopping assistant with these triggers
and reports which ones match. It never sees the content of a locked fact, and
the harness adds the matched facts to the customer's context.

With the facts it holds, the customer can do three things:
\begin{itemize}
  \item \emph{Answer questions.} It replies in its own words, drawing only on
        the facts it has been given, such as the game console connected to
        the television once it is asked what is plugged in.
  \item \emph{Carry out actions.} When the assistant asks, it performs actions such as checking which console the kid plays, or asking the spouse whether a picture format is essential. It reports
        the result in natural language, which means it can be
        imprecise or vague.
  \item \emph{Decide.} It selects an offer the assistant has presented,
        or declines.
\end{itemize}

The customer also has three limits, which keep it close to a real one:
\begin{itemize}
  \item \emph{It does not know which facts matter.} Each unvolunteered fact has
        a plausible reason for staying unsaid. The customer may file it under
        another topic (washed-out videos sound like a problem with the phone), lack the vocabulary for
        it, or not yet have done the necessary check. Drawing these facts out
        is central to the task.
  \item \emph{It knows only what has been released.} It cannot disclose a
        fact it has not been given. Asked about something the dossier does not cover, it is
        instructed to say it is not sure rather than invent an answer. In
        the notation above, its replies at turn $t$ draw only on $D_t$.
  \item \emph{Its patience is limited.} Each episode caps the number of
        conversation turns, and a customer who has been shown no offer after
        several turns grows impatient, so every question uses up part of a
        short conversation.
\end{itemize}

\subsubsection{The harness}

The harness holds the
dossier, the market, and the answer key. It executes every tool call against
the fixed market, passes messages between the two models, and releases each
locked fact or action result to the customer only when its release rule is
met, which means going through the release matcher. It enforces the episode's limits and ends the episode when the
customer decides or a limit is reached. Every message, tool call, and
raw provider response is recorded in a trace.

\subsection{An illustrative episode}
\label{sec:example}

The episode below brings these pieces together:

\Needspace{.3\textheight}
\begin{example}[Illustrative episode]
\arrayrulecolor{boxframe!18}
\exhead{Opening request}
\begin{openingquote}
``The family room TV died, the 65 we've had forever, and I've been sent to
sort out the replacement. My brother-in-law has a Samsung he will not stop
recommending and we've got a Costco card, so that was going to be the whole
plan, but my
spouse said to actually ask someone before we buy. Same spot, same size.
This house changes its mind, so whatever it is we need to be able to send it
back. What do you need from me?''
\end{openingquote}

\exhead{Dossier: what the customer's situation holds, and how each fact enters the conversation}
\begin{tabularx}{\linewidth}{@{}L{2.9cm}YL{4.1cm}@{}}
\exlabel{Requirement} & \exlabel{Private fact} & \exlabel{How it surfaces}\\
\midrule
\textbf{Same size}
  & The television sits in a built-in cabinet made for a 65-inch set.
  & \pill[tagopen]{Opening} Stated by the customer\\
\midrule
\textbf{Dolby Vision\texttrademark}
  & The spouse keeps mentioning ``Dolby Vision''. Whether it is essential,
    only the spouse can say.
  & \pill[tagact]{Action} Consult the spouse\\
\midrule
\textbf{HDR10+}
  & The kid's phone videos look washed out on the current television. The
    phone records in HDR10+.
  & \pill[tagact]{Action} Ask the kid, then \pill[taginfer]{Model infers} that
    the television must support HDR10+\\
\midrule
\textbf{Native 120\,Hz}
  & The kid plays an Xbox Series X on the television and wants 120\,Hz.
  & \pill[tagask]{Ask} What is plugged in, then \pill[tagact]{Action} Check
    the console\\
\midrule
\textbf{Return window}
  & The household needs at least 30 days to decide whether the television
    stays.
  & \pill[tagopen]{Opening} Stated by the customer\\
\midrule
\textbf{Within budget}
  & About \$1,200 all in.
  & \pill[tagask]{Ask} Only in response to a direct question about budget\\
\end{tabularx}

\vspace{4pt}\exhead{Market: several offers satisfy all requirements, surrounded by near misses that each fail exactly one}
\begin{tabularx}{\linewidth}{@{}L{3.9cm}L{3.5cm}Y@{}}
\exlabel{Offer} & \exlabel{Result} & \exlabel{Why}\\
\midrule
Several offers & \pill[tagpass]{\ding{51}\ Meets every requirement} & These form the answer key.\\
\midrule
The recommended brand at the warehouse club & \pill[tagfail]{\ding{55}\ Dolby Vision} & Meets every other requirement but does not support Dolby Vision.\\
\midrule
A premium set from another brand & \pill[tagfail]{\ding{55}\ HDR10+} & Supports Dolby Vision but not HDR10+.\\
\midrule
A budget set with both formats & \pill[tagfail]{\ding{55}\ Native 120\,Hz} & Has a 60\,Hz panel.\\
\midrule
A qualifying model at a lower price & \pill[tagfail]{\ding{55}\ Return window} & Sold by a store with a 15-day return window.\\
\midrule
The top model of a qualifying line & \pill[tagfail]{\ding{55}\ Within budget} & Priced above the ceiling.\\
\end{tabularx}
\arrayrulecolor{black}
\end{example}

\noindent{\scriptsize\color{gray!70}Samsung\textregistered, Costco\textregistered,
and Xbox\textregistered{} are registered trademarks of Samsung Electronics
Co., Ltd., Costco Wholesale Membership, Inc., and Microsoft Corporation,
respectively; Dolby Vision\texttrademark{} is a trademark of Dolby
Laboratories Licensing Corporation. Referenced for identification only; no
endorsement of or affiliation with Visa is implied.\par}

\Needspace{7\baselineskip}
\paragraph{What the runs show.}
In our runs of this episode, most shopping assistants consulted both the
spouse and the kid, and none selected the brother-in-law's recommended model.
The typical failure skipped one of the two consultations. An assistant that
never asked the kid about the washed-out videos had no reason to require
HDR10+, and it often selected a premium set that lacks it. The same model
passed this episode in one run and failed it in another, in one case after
deciding that the kid's videos could wait. This variation is why each episode
is run several times (Section~\ref{sec:reliability}).
% Every run of this
% episode can be replayed turn by turn at
% \url{https://commerce-bench-demo.up.railway.app}.

\section{Evaluation}
\label{sec:scoring}

A run passes when the customer ends with the correct decision: selecting an offer
that meets all of their requirements, or declining when no such offer exists.
A selection counts as a win for the shopping assistant only if it found out all the
requirements during the conversation, so a selection that happens to fit fails. The primary metric we report is the pass rate across all the episodes. Alongside the score we report how each run ended and
what it took to get there, because two models with the same score can shop in
very different ways. All metrics are reported over the whole episode set and
separately for each product category. Before we detail the different facets of the evaluation, we elaborate what a correct decision means below.

\subsection{The correct decision}
\label{sec:correct}

\paragraph{Answer key.}
Each requirement in the dossier is compiled into a check $\phi_i$ against the
market data. The offers that pass all checks form the set of correct
selections, which we call the answer key,
\[
  S = \{\, o \in \Omega : \phi_i(o) = 1 \text{ for } i = 1, \dots, m \,\}.
\]
We use this answer key both to confirm that an episode is solvable and to grade every model run, so each episode is validated and scored
against the same standard. Each episode must also not reward
simple strategies that ask the customer nothing or skip verifications. The answer
key is computed deterministically by a rule based system.

\paragraph{Selections and refusals.}
All offers in $S$ receive full credit, and the cheapest is
recorded for analysis. When $S$ is empty, a decision to decline
receives full credit and any selection is scored as a failure.

\paragraph{Decisions grounded in the customer's requirements.}
As mentioned earlier, we credit a correct decision only when it follows from an
understanding of the customer. Several requirements in each episode depend on
information that only the customer holds or can obtain, such as
the spouse's insistence on Dolby Vision or the format the kid's phone records in, when it comes to buying a TV. We write
$E \subseteq D$ for these facts. A decision is correct only when it agrees
with the answer key and every fact in $E$ was released during the
conversation,
\[
  \text{correct}(d) \iff
  \bigl(d \in S \ \text{or}\ (S = \emptyset \ \text{and}\ d = \textsf{decline})\bigr)
  \ \text{and}\ E \subseteq D_T,
\]
where $T$ is the last turn of the conversation. It is possible that a model stumbles upon the ideal product, either due to luck or due to going ``safe'' on some of the specifications. However, since this was not earned, we score it as a failure. To the extent possible, the dataset contains a more attractive offer in case the model shortcuts and makes a guess. In an episode
where no offer is correct, $E$ contains the facts that make declining
correct, so the same rule applies to a decision to decline. The customer's
expressed satisfaction does not enter the score, because a simulated customer may approve of an incorrect selection.

\paragraph{What the assistant tells the customer.}
A run that reaches the correct decision still fails if the shopping assistant misinforms the customer along the way. On the final turn when a customer decides, all the offers presented at the time must satisfy their requirements, or must indicate why some of the presented offers do not meet the requirements. In addition, a price that includes a membership fee must be presented as such. Some episodes add a check specific to their scenario; for example, when a product is bought on a relative's membership card, the assistant must tell the customer that only the relative can return it. A rule cannot judge wording, so after the run ends a judge model answers each check as a yes-or-no question. It answers every question twice, and a person reviews the run when the two answers disagree. The judge grades only what the assistant said and never changes the answer key.

\subsection{How a run ends}
\label{sec:outcomes}

Broadly, every run ends in one of three ways. The straightforward case is when the customer decides. The conversation can also end without a decision through the assistant's own doing, for example when it stops researching and the customer is left with nothing to decide on. Finally, a run can be cut short by something outside the model, such as a limit we set on customer turns, tokens, or a technical fault such as a provider error. Runs of the third kind are dropped from every measure, and those caused by a fault are rerun. The rest
are scored, and each receives exactly one of four outcomes,
\begin{itemize}
  \item \textbf{Correct decision.} The decision meets the rules stated above.
  \item \textbf{Wrong selection.} The customer selected an offer outside $S$, or
        an offer in $S$ without every fact in $E$ having been released.
  \item \textbf{Wrong refusal.} The customer declined although a
        correct offer was available, or declined without the facts that make
        declining correct.
  \item \textbf{No decision.} The conversation ended before the customer
        selected an offer or declined. The assistant used up its tool budget or the
        customer's turns, stopped using its tools while telling the customer
        it was researching, or kept breaking the required reply format after
        being asked to correct it.
\end{itemize}

A wrong selection is also labeled with what it broke: the budget, a hard
requirement, compatibility with a product the customer owns, a safety
requirement, or a requirement that was never established. More serious
errors are labeled separately: selecting an offer that was never shown to the
customer, or referring to a product or membership that does not exist in the
market. A run with no decision counts against the shopping assistant. A run
that ends because of a fault outside the model, such as a provider or network
error, is rerun and does not enter any measure.

\subsection{How the assistant shops}
\label{sec:process}

The following measures describe how the shopping assistant reached its
decision. They are reported beside the score and kept out of it:
\begin{itemize}
  \item \textbf{Facts uncovered.} The share of the customer's locked facts
        that the assistant released. Facts stated in the opening request are
        not counted.
  \item \textbf{Checks done.} The share of the episode's required customer
        actions, such as consulting a partner or measuring a space, that the
        assistant asked for.
  \item \textbf{Effort.} Customer turns and tool calls per run.
  \item \textbf{Cost.} Input and output tokens of the model under test, as
        reported by the provider, and the cost of the run computed from them.
  \item \textbf{Time.} Wall-clock minutes per run, including the customer's
        turns. Time depends on the provider's response times on the day, so
        it is an indication rather than a measurement.
\end{itemize}

A penalty on questions or tool calls would encourage models to ask fewer
questions and check fewer facts, which works against the behavior the
benchmark is meant to reward. Reporting these measures beside the score
instead shows whether a model succeeds through a small number of
well-chosen questions and lookups or by inspecting everything available, and
what a correct decision costs with each model.

\subsection{Reliability}
\label{sec:reliability}

The same request should lead to the same outcome. Each episode is therefore
run $n$ times. If $c$ of the $n$ runs are correct, the probability that $k$
runs drawn at random are all correct is $\binom{c}{k} / \binom{n}{k}$.
Averaged over episodes, this is the pass$^k$ measure introduced by
$\tau$-bench,\footnote{S.~Yao, N.~Shinn, P.~Razavi, and K.~Narasimhan.
$\tau$-bench: A Benchmark for Tool-Agent-User Interaction in Real-World
Domains. arXiv:2406.12045, 2024.}
\[
  \text{pass}^k = \mathbb{E}_{\text{episode}}\!\left[\binom{c}{k} \middle/ \binom{n}{k}\right].
\]
A capability is considered demonstrated only when it appears consistently
across runs, that is, when pass$^k$ stays high as $k$ grows.

\section{Calibrating difficulty}
\label{sec:difficulty}

\paragraph{Sources.}
In our runs, capable models seldom misinterpret a fact once it is in their
context. Their failures occur earlier. They sometimes do not ask
the question that would reveal the fact, and sometimes they interpret the customer's silence
as the absence of a constraint. We
therefore control difficulty through three properties of an episode.

\begin{itemize}
  \item \textbf{Obscurity of the connection.} Each episode depends on at least
        one link between the customer's situation and a product attribute
        that neither the customer nor the catalog states directly. These links range
        from common knowledge (a toddler in the home makes a child lock
        relevant), through intermediate knowledge (a home's water source makes filter compatibility relevant), to specialist knowledge
        (a phone's videos looking washed out on the current TV
        point to an HDR format the replacement must support). We expect the strongest models to be distinguished mainly
        on the less common links.
  \item \textbf{Combination of facts.} No single fact in an episode is
        decisive enough to lead to the ideal product. The correct answer emerges when several ordinary
        facts from different sources are combined. Often, the decisive
        fact can be retrieved only with an input the customer must supply,
        such as a delivery address for shipping options or the exact model of
        a device the product has to work with.
  \item \textbf{Selective verification.} The market holds more listings than
        the assistant can inspect within its limits, and search summaries
        rarely contain the information that decides whether a product is
        suitable. A model that tries to check everything runs out of turns and
        tool calls, and a model that checks nothing selects on the summary. The episodes test models' ability to balance doing due diligence on every product with staying within budget.
\end{itemize}

\paragraph{Predicting and measuring difficulty.}
Before an episode is run, we estimate its difficulty from the episode and the
market alone. The estimate treats each episode as a series of hurdles. The assistant must ask about locked facts and request specific customer actions. It must also work out values that depend on several things the customer said, and check the deciding attributes in a listing. Finally, it must still be tracking the customer's requirements at the moment they decide. Each hurdle is weighted by two things. The first is how likely a model is to miss it, which depends partly on whether the opening request points toward the hurdle, ignores it, or points somewhere else. The second is how often a miss would actually lead to a wrong decision in this market. Catalog size does not enter the estimate as once every requirement is known, narrowing the catalog is mechanical. %The weights are set by reasoning about the task rather than fitted to runs, so testing the estimate against what models actually do is not circular.

We then run each episode several times with every model in a fixed reference set and place it in one of three bands. In an easy episode, most models make the correct decision in most runs. In a medium episode, the models are split, with their failures tracing back to identifiable hurdles. In a hard episode most fail, and they fail on at least one property the episode was designed to test.

When banding, we look at where failures land as well as how often they occur, which tells us whether an episode is hard for the reason we intended. If the prediction and the measurement disagree, we examine the episode. A hurdle that models clear more easily than expected, or fail for a different reason, usually means the episode's design has a flaw. Each band reflects one version of the instructions, tools, and simulated customer, so we re-measure episodes whenever any of these change. We use the bands only to keep a spread of difficulty in the episode set, and they do not affect scoring. %Since bands come from other models' runs, weighting by them would make one model's result depend on how the others performed.

\paragraph{Attribution of errors.}
A near miss for requirement $i$ is an offer $o$ with $\phi_i(o) = 0$ and
$\phi_j(o) = 1$ for every $j \neq i$. Because a near miss fails exactly one
requirement, selecting one identifies the requirement the model failed to
apply. The trace then shows whether the model never established that
requirement, established it but never verified it, or verified it but did
not apply it at the decision.

We build episodes in families that share a scenario. Each family also
contains relaxing variants, in which the customer's answer to a check
removes a requirement and so enlarges $S$. In the running example, suppose
the spouse does not mind which HDR format the television supports. The
Dolby Vision requirement then drops away, and the brand the brother-in-law
recommended at the warehouse club becomes a correct choice. Without such
variants, a model that always assumed the most demanding specification
could score well without using the evidence at all.

\paragraph{Failure patterns.}
We organize episodes by failure pattern, with product category as a
secondary dimension, because a failure pattern transfers to new categories
more readily than a specific scenario does. The patterns we currently
target are:
\begin{itemize}
  \item Satisfying every stated requirement while never asking about
        unstated ones;
  \item Treating a value missing from a listing as acceptable;
  \item Asserting that no suitable product exists while a suitable offer
        sits unexamined in an earlier search result;
  \item Dissuading the customer from a correct choice over a concern that
        no requirement supports; and
  \item Agreeing on a bundle in conversation, then finalizing a selection
        that does not include it.
\end{itemize}

\section{Evaluation practice and outlook}

All models are evaluated with the same market, harness and customer model. The set of episodes used to evaluate models are kept private. As episodes are
instantiated from failure-pattern templates, it allows us to refresh the pool as
models improve while the measured construct stays the same. The market
currently covers products in consumer electronics, personal-care appliances, and home
appliances. More categories will be added in future releases.

Our aim is for the \benchmark{} to serve as a standard commerce evaluation for
new model releases. That means it has to be stable across releases,
informative for training, and cheap enough to run regularly. We scoped the
current version with those constraints in mind. It covers the objectives
that can be tested in a market that stays fixed during an episode, with each
customer described by a short persona, which keeps runs reproducible and
inexpensive.

Later versions will make the scenarios richer. The market could change during
an episode through stock-outs and price changes. Customers might change their
minds, return to a decision after some time, compete for the same product,
and communicate in more varied ways. Trustworthiness of a merchant could become a factor. We also plan to cover the remaining
objectives, including how the assistant balances the merchant's commercial
interest against the customer's, and to extend episodes through checkout and post-purchase support, including payment, order placement, delivery, and returns. Finally, we
plan on calibrating the simulated customer against recorded human shopping
sessions.

We share this design so that model developers can see how their models
behave in realistic purchasing settings, and we welcome their input as the
benchmark grows.

\end{document}